# Decoupled Schur Allocation: A Two-Channel Bridge between Risk Parity and Minimum Variance

Petar Knežević[1] and Petra Posedel Šimović[2]

**Abstract.** We study a recursive allocation scheme that connects hierarchical risk parity with the unconstrained minimum-variance portfolio. The construction propagates a Schur-complement covariance and a residualized target separately, allowing the deformation of the risk metric and the residualization of the target to be controlled by two parameters. For the specified recursion, we prove exact recovery of both endpoints, spectral bounds at every depth and real-analyticity of the unnormalized allocation. Budget normalization can nevertheless fail at finitely many points on the one-parameter diagonal. We characterize this failure for two assets and show that, when target residualization is switched off, the portfolio is strictly long-only for every value of the metric parameter. Numerical experiments distinguish this normalization mechanism from deterioration in matrix conditioning. In a study of seven empirical universes, the best retrospectively selected diagonal allocation reduces volatility relative to the tree-matched HRP benchmark by 7.4% to 40.0%. An interior parameter improves significantly on minimum variance within one universe, although the finding does not remain significant after correction across universes. Leverage constraints remove much of the improvement in several cases. The results clarify both the mathematical connection between hierarchical and minimum-variance allocation and the conditions under which an intermediate allocation can be useful.

## 1 Introduction

Minimum-variance portfolio construction requires a decision about how much information to use from an estimated covariance matrix. Within the framework of Markowitz (1952), the unconstrained solution uses the full inverse covariance matrix. This gives a direct treatment of diversification and hedging, but also makes the allocation sensitive to estimation error, as discussed by Jobson and Korkie (1980) and Michaud (1989). The difficulty is therefore not the existence of an explicit solution. It is the reliability of the information on which that solution depends.

López de Prado (2016) introduced hierarchical risk parity (HRP) as a recursive approach to this problem. The covariance estimate determines a clustering and an ordering of assets. Capital is then distributed through successive splits using within-cluster risk estimates, without inversion of the full covariance matrix. At a given split, the cross-cluster covariance block does not enter the allocation ratio directly, although it has already influenced the clustering. This reduces the use of estimated cross-cluster relationships, but also discards hedging information that may be useful. Subsequent work has modified the clustering and allocation rules (Raffinot 2017, 2018), incorporated constraints (Pfitzinger and Katzke 2019), and used tail dependence in multi-asset allocation (Lohre et al. 2020). These developments show the flexibility of hierarchical construction; they do not, by themselves, determine how much of the cross-cluster covariance should enter a given allocation.

[1] InterCapital, Zagreb, Croatia, petar.knezevic39@gmail.com

[2] University of Zagreb Faculty of Agriculture, pposedel@agr.hr, corresponding author

Cotton (2024) related hierarchical allocation to minimum variance through the block inversion identity. The identity separates the global solution into problems involving Schur complements and corrected target vectors. Damping these corrections gives a family of recursive allocations. Cotton’s Table 1 already allows distinct parameters for the covariance and target terms, while the principal discussion couples them. Knežević and Posedel Šimović (2026) developed and examined separate parameters within that augmented-covariance approach, including their selection over time. Software implementations, such as skfolio (Nicolini, Manzi and Delatte 2025), make Schur-based allocation available in practice. More recently, Cotton (2026a, 2026b) has studied reliability-based damping and bridges from nested clustered optimization, while Wuebben (2026) has considered hierarchical and iterative constructions for general mean-variance portfolios.

The present paper studies a different recursive representation. We retain the covariance and target as separate objects at every node, instead of absorbing the target into an augmented covariance. This permits a direct analysis of their respective effects. The construction specifies the branch scalings and the terminal rule explicitly. With these choices, the diagonal family recovers the HRP allocation associated with the chosen tree at one endpoint and the unconstrained minimum-variance allocation at the other. The interior is a particular allocation path, not a uniquely determined consequence of block inversion. Its dependence on the terminal rule is therefore part of the analysis.

Our contributions are as follows. First, we give the separated recursion and establish its endpoint identities and scaling properties. Secondly, we prove that all intermediate covariance matrices remain positive definite, with eigenvalues bounded by those of the input matrix. We also show that the unnormalized allocation is real-analytic, whereas the normalized portfolio can fail to exist at interior parameter values. Thus well-conditioned matrix calculations do not, by themselves, ensure a well-defined fully invested portfolio. Thirdly, separating the two channels allows us to identify the source of this failure. Metric deformation without target residualization produces strictly positive weights and gross leverage equal to one. Target residualization can instead make long and short exposures cancel in the budget. We give an explicit characterization for two assets and show that the singular set may intersect the diagonal. Finally, numerical experiments and an empirical study examine the size and practical relevance of these effects.

The empirical evidence needs to be distinguished from the endpoint identities. On seven universes, the best point on the diagonal has lower realized volatility than HRP by 7.4% to 40.0%, but five optima are the minimum-variance endpoint itself. An interior point improves significantly on minimum variance within one universe; the result is not significant after an additional correction across universes. Moreover, the best parameter is selected retrospectively from the evaluation sample, even though portfolio weights at each date use a preceding estimation window. The results therefore describe the behaviour of the allocation family and do not establish the performance of an implementable parameter-selection rule. Comparisons with covariance shrinkage, long-only minimum variance and leverage caps further delimit the practical gain.

The remainder of the paper is organized as follows. Section 2 specifies the model, including the split rule and the two channels. Section 3 establishes the theoretical properties and explains their implications for portfolio normalization. Section 4 presents numerical exercises and simulations. Section 5 applies the method to daily financial data. Section 6 concludes and discusses further developments. Data details and the numerical verification summary are collected in the appendices.

# 2 The model

This section defines the allocation completely. The starting point is the block inversion identity, but a bridge between its minimum-variance endpoint and HRP also requires choices about branch scaling, terminal allocation and the split tree. We state these choices explicitly so that the theoretical and numerical results refer to the same procedure.

## 2.1 Covariance matrix and hierarchical partition

Let $\Sigma \in \mathbb{R}^{n \times n}$ be symmetric and positive definite. We write $\mathbf{1}_p$ for the vector of ones of length $p$, omitting the subscript when no ambiguity arises. The symbols $t$, $w$ and $x$ denote a propagated target, an unnormalized allocation and a budget-normalized portfolio, respectively. A volatility is denoted by $\sigma$ and a cluster variance by $\nu$.

Assets are ordered by single-linkage clustering with distance $d_{ij} = \sqrt{(1 - \rho_{ij})/2}$, followed by the seriation step of López de Prado (2016). We work in the resulting permuted coordinates. Once obtained, the permutation and binary split tree are fixed throughout the recursion. At any internal node, write

$$M = \begin{pmatrix} A & B \\ B^{\mathsf{T}} & D \end{pmatrix}, \qquad t = \begin{pmatrix} t_A \\ t_D \end{pmatrix}, \quad A \in \mathbb{R}^{p \times p},\ D \in \mathbb{R}^{q \times q}. \tag{1}$$

For a positive definite block $Q$, define its inverse-variance representative and cluster variance by

$$u(Q) = \frac{\mathrm{diag}(Q)^{-1}\mathbf{1}}{\mathbf{1}^{\mathsf{T}}\mathrm{diag}(Q)^{-1}\mathbf{1}}, \qquad \nu(Q) = u(Q)^{\mathsf{T}} Q\, u(Q). \tag{2}$$

Here $\mathrm{diag}(Q)$ is the diagonal matrix formed from the diagonal of $Q$. HRP distributes capital between the two children in the proportions $\nu(D){:}\,\nu(A)$ and repeats this operation down the tree.

The split rule is an input $S = (S_{\mathrm{top}}, S_{\mathrm{sub}})$. At the top level, the midpoint rule cuts the ordered list at $\lfloor n/2 \rfloor$, whereas the merge-height rule uses the two children at the root of the dendrogram. Subsequent splits either bisect each block at its midpoint or follow the dendrogram. The results in Section 3 hold for every fixed binary tree. Section 5 uses $S = (\text{merge height,midpoint})$. Accordingly, HRP in the empirical comparisons means the HRP allocation rule on that same tree; it need not coincide with the original midpoint implementation.

## 2.2 Schur complements and residual targets

The block inversion identity gives

$$M^{-1}t = \begin{pmatrix} (A^c)^{-1} b_A \\ (D^c)^{-1} b_D \end{pmatrix}, \tag{3}$$

where

$$
\begin{aligned}
A^c &= A - BD^{-1}B^\mathsf{T}, & b_A &= t_A - BD^{-1}t_D, \\
D^c &= D - B^\mathsf{T}A^{-1}B, & b_D &= t_D - B^\mathsf{T}A^{-1}t_A.
\end{aligned}
\tag{4}
$$

For $t = \mathbf{1}$, this is the unnormalized minimum-variance allocation. The matrix $A^c$ is the covariance of the residual from the linear projection of the first group on the second. Under joint Gaussianity it is also the conditional covariance. It measures the risk remaining after the cross-block hedge has been taken into account. The vector $b_A$ is the corresponding residual target. The second child has the analogous interpretation.

The two objects in (4) play different roles: the covariance determines the metric used to evaluate risk, and the target determines the direction to which that metric is applied. We retain both objects in the recursion. This also makes dimensions explicit when the two children have different sizes.

### 2.3 Decoupled Schur allocation

Let $g, h \in [0,1]$ be the metric and target parameters, respectively. The same pair is used at every node. We denote the recursive output by $F(M, t; g, h, S)$. The one-parameter, or symmetric, family is its diagonal $g = h = \gamma$; symmetry here refers to the shared parameters, not to equal cluster sizes.

**Algorithm 1. Decoupled Schur allocation.** For a fixed split tree, positive definite input $M$ and target $t$, perform the following operations.

1. If $M$ is scalar, with entry $v > 0$, return $t/v^g$.

2. Otherwise partition $M$ and $t$ as in (1), and form

$$
C = A - gBD^{-1}B^\mathsf{T}, \qquad E = D - gB^\mathsf{T}A^{-1}B. \tag{5}
$$

3. Set $\nu_A = \nu(C)$ and $\nu_D = \nu(E)$, and compute

$$
\alpha_A = 1 - (1 - g)\frac{\nu_A}{\nu_A + \nu_D}, \qquad \alpha_D = 1 - (1 - g)\frac{\nu_D}{\nu_A + \nu_D}. \tag{6}
$$

4. First scale both targets, $s_A = \alpha_A t_A$ and $s_D = \alpha_D t_D$, and then residualize them:

$$
b_A = s_A - hBD^{-1}s_D, \qquad b_D = s_D - hB^\mathsf{T}A^{-1}s_A. \tag{7}
$$

5. Return the concatenation of $F(C, b_A; g, h, S)$ and $F(E, b_D; g, h, S)$, using the prescribed subtree in each call.

The top-level allocation and normalization are

$$
w(g, h) = F(\Sigma, \mathbf{1}; g, h, S), \quad z(g, h) = \mathbf{1}^\mathsf{T} w(g, h), \quad x(g, h) = \frac{w(g,h)}{z(g,h)}. \tag{8}
$$

Normalization is performed once, at the top level, and only when $z \neq 0$. We abbreviate the diagonal quantities to $w(\gamma)$, $z(\gamma)$ and $x(\gamma)$. Both scaled targets in step 4 must be computed before either residual target is formed.

At $g = h = 0$, the branch factors in (6) are the HRP capital fractions, residualization is absent, and the leaf returns its target unchanged. At $g = h = 1$, both factors equal one and the recursion applies (3) repeatedly. These observations are proved in Section 3. They explain why the branch and leaf rules are included alongside the damped Schur complements.

For an interior value, $\alpha_A$ and $\alpha_D$ are branch scalings rather than capital shares: they sum to $1 + g$, residualization combines the scaled targets across branches, and the leaves rescale them again. Realized capital shares emerge only after the complete recursion and normalization. For example, the diagonal net exposure on $I_2$ is $1 + \gamma$, whereas on $4I_2$ it is $(1 + \gamma)4^{-\gamma}$, decreasing between its endpoint values 1 and $1/2$. The size of the unnormalized output therefore has no general monotone interpretation.

### 2.4 Channel assignment and terminal rule

The metric parameter $g$ enters the covariance deformation, the branch factors and the leaf exponent. The target parameter $h$ enters only (7). This assignment is a modelling convention: the branch factors scale targets, but are themselves computed from cluster variances. Assigning their interpolation parameter to $h$ instead defines a different interior family. The positivity argument in Section 3.4 remains valid under that alternative; the explicit singular curve does not remain unchanged.

The exponential leaf rule $t/v^g$ is our primary specification. An alternative considered below is the linear divisor $t/((1 - g) + gv)$. More generally, a leaf of the form $tf(v, g)$ with $f > 0$, $f(v, 0) = 1$ and $f(v, 1) = 1/v$ preserves the endpoint identities and the long-only edge. Analyticity results require suitable joint real-analyticity of $f$ in its arguments, not merely endpoint agreement. The interior allocation and the singular set depend on the choice of $f$. Under the linear divisor all recursive quantities are rational functions of the parameters, allowing polynomial root-isolation methods after denominators have been cleared.

These specifications distinguish the present model from Cotton’s augmented-covariance formulation. The latter allows choices of cluster fitness and terminal allocation, so its endpoint properties must be stated for those choices. With the HRP cluster variance and inverse-variance terminal rule, the HRP endpoint is recovered, but exact minimum-variance recovery is not generic. With minimum-variance fitness, the full-coupling endpoint can be exact, while the uncoupled endpoint uses within-block minimum variance rather than HRP. Section 4.2 reports the comparisons in the numerical exercises. We do not infer an impossibility result for every possible choice of fitness or terminal rule. Our claim is that Algorithm 1 specifies one recursion for which both endpoint identities can be proved directly.

## 3 Theoretical properties

We first establish that the matrix calculations are well defined and that the desired endpoints are recovered. We then consider a separate question: whether the resulting direction can always be normalized to a fully invested portfolio. The distinction is essential. Positive definite intermediate matrices do not exclude cancellation of positive and negative positions in the budget.

### 3.1 Spectral bounds and elementary properties

**Lemma 3.1.** Let $\Sigma \succ 0$ and $g \in [0,1]$. Every intermediate covariance $Q$ produced by Algorithm 1 satisfies

$$\lambda_{\min}(\Sigma) \leq \lambda_{\min}(Q) \leq \lambda_{\max}(Q) \leq \lambda_{\max}(\Sigma), \qquad \kappa_2(Q) \leq \kappa_2(\Sigma). \tag{9}$$

The matrices depend on $g$ alone. All inverses exist and all cluster variances are strictly positive.

*Proof.* At a node with matrix $M$, $C = (1 - g)A + g(A - BD^{-1}B^{\mathsf{T}})$. The principal block $A$ has smallest eigenvalue at least $\lambda_{\min}(M)$. Moreover, $A - BD^{-1}B^{\mathsf{T}}$ is the inverse of the corresponding principal block of $M^{-1}$, and therefore has the same lower bound. Convex combination preserves that bound. Since $C \preccurlyeq A$, its largest eigenvalue is at most $\lambda_{\max}(M)$. The same argument applies to $E$, and induction from the root, where $M = \Sigma$, gives (9). Positive definiteness implies $u(Q)^\top Q u(Q) > 0$. The target parameter never enters a covariance calculation. ▫

The bounds concern exact arithmetic. They do not remove estimation error in $\Sigma$ or errors from finite-precision subtraction. They do show that a singularity of (8) cannot be attributed to an intermediate covariance becoming singular while the input remains positive definite.

**Lemma 3.2.** For fixed $\Sigma, g, h, S$, the map $t \mapsto F(\Sigma, t; g, h, S)$ is linear and injective. Under the exponential leaf, for every $c > 0$,

$$F(c\Sigma, t; g, h, S) = c^{-g} F(\Sigma, t; g, h, S). \tag{10}$$

*Proof.* Each target operation is linear. To prove injectivity, the leaf divides by a positive number. At an internal node, positive branch scaling is followed by the linear map

$$R_h = \begin{pmatrix} I & -hBD^{-1} \\ -hB^\top A^{-1} & I \end{pmatrix}. \tag{11}$$

Positive definiteness of $M$ implies that the eigenvalues of $A^{-1/2}BD^{-1}B^\top A^{-1/2}$ lie in $[0,1)$. Hence $I - h^2 A^{-1}BD^{-1}B^\top$ is nonsingular for $h \in [0,1]$, and so is $R_h$. Induction proves injectivity of the complete map. For (10), multiplying $M$ by $c$ multiplies both deformed blocks and both cluster variances by $c$, leaving their ratio and the residualization maps unchanged. At a leaf the multiplier is $c^{-g}$; induction completes the proof. ▫

Consequently $w(g, h) \neq 0$ throughout the square. By the continuity established in Proposition 3.4. its norm on the square has a positive minimum and a finite maximum. Equation (10) also implies that a common change of covariance units leaves the normalized exponential-leaf portfolio unchanged. This invariance does not generally hold for the linear divisor.

### 3.2 Recovery of HRP and minimum variance

**Proposition 3.3.** On the same permutation and split tree, $w(0,0)$ equals the HRP allocation, with $\mathbf{1}^\top w(0,0) = 1$. For every target $t$,

$$F(\Sigma, t; 1,1, S) = \Sigma^{-1} t, \qquad x(1,1) = \frac{\Sigma^{-1}\mathbf{1}}{\mathbf{1}^\top \Sigma^{-1}\mathbf{1}}. \tag{12}$$

*Proof.* At $(0,0)$ the deformed blocks are unchanged, (6) gives the HRP split, residualization is absent, and the leaf is the identity. Each weight is the product of the HRP branch factors on its root-to-leaf path. These products sum to one. At $(1,1)$ both factors in (6) equal one. The leaf returns the scalar inverse applied to its target, and (3) gives the inductive step. The denominator in (12) is strictly positive because $\Sigma^{-1} \succ 0$. ▫

HRP recovery is relative to the specified tree; minimum-variance recovery is independent of that tree. The proposition establishes exactness for the given construction, without making a claim that the interior path is canonical.

### 3.3 Regularity and budget normalization

**Proposition 3.4.** Fix the permutation and split tree. The map $(g, h) \mapsto w(g, h)$ is real-analytic on a neighbourhood of $[0,1]^2$ and jointly continuous in the positive definite input, target and parameters.

The zero set of $z(g,h)$ has empty interior and two-dimensional Lebesgue measure zero. On the diagonal,

$$Z_{\Sigma} = \{\gamma \in [0,1]: z(\gamma) = 0\} \tag{13}$$

is finite and excludes both endpoints. The normalized portfolio is real-analytic wherever its denominator is nonzero. As a zero is approached from the domain of normalization, gross leverage diverges:

$$\| x(g,h) \|_1 = \frac{\|w(g,h)\|_1}{|z(g,h)|}. \tag{14}$$

*Proof.* The recursion consists of arithmetic operations, inverses of positive definite matrices, positive cluster-variance denominators, and leaf factors $v(g)^{-g} = \exp(-g \log v(g))$. Lemma 3.1 supplies strict positivity throughout the compact parameter square. For a fixed finite tree these operations extend analytically to an open neighbourhood of the square. Since $z(0,0) = 1$, the analytic function $z$ is not identically zero, and its zero set has empty interior and measure zero. Its restriction to the diagonal is analytic on a neighbourhood of $[0,1]$ and is not identically zero. Its zeros are isolated and hence finite on that compact interval. Proposition 3.3 excludes the endpoints. Finally, Lemma 3.2 prevents the numerator of (14) from vanishing, proving the divergence. ▫

If $Z_{\Sigma}$ is empty, the normalized diagonal is a continuous path joining the endpoint portfolios. If it is nonempty, continuity applies separately on each component of its domain; there is no globally defined normalized bridge. The examples in Section 4.1 demonstrate both an interior singularity and a pair of zeros missed by a coarse grid. A positive budget at all grid points is therefore not a certificate of positivity between them. Monitoring gross leverage provides information about cancellation, whereas a condition-number check addresses a different issue.

The fixed-tree assumption is material. The proposition concerns the allocation conditional on a given hierarchy. It does not assert continuity across changes of clustering or split topology as the covariance estimate varies.

### 3.4 The long-only edge and the two-asset singular curve

**Proposition 3.5.** For every fixed $\Sigma \succ 0$ and tree, all entries of $w(g,0)$ are strictly positive for $g \in [0,1]$. Hence $z(g,0) > 0$ and $\| x(g,0) \|_1 = 1$. There is an $\varepsilon > 0$, depending on the input and tree, for which the allocation remains strictly long-only on $[0,1] \times [0,\varepsilon)$.

*Proof.* The initial target is strictly positive. At $h = 0$, residualization does not alter the scaled targets. Both branch factors are strictly positive for every $g \in [0,1]$, including the value one at $g = 1$. Positive targets therefore remain positive at every node, and positive leaf divisors preserve their sign. Joint continuity and compactness of the edge give a uniform positive neighbourhood. The leverage statement follows from positive weights summing to one. ▫

This result also holds if the interpolation in (6) uses $h$ rather than $g$, since the factors remain positive. It requires no sign restriction on the original correlations. It identifies target residualization as necessary for a normalization singularity in the present construction, but does not say that every nonzero target parameter causes one.

For two assets we can say more. Write

$$\Sigma = \begin{pmatrix} \sigma_1^2 & \rho\sigma_1\sigma_2 \\ \rho\sigma_1\sigma_2 & \sigma_2^2 \end{pmatrix}, \qquad \sigma_1, \sigma_2 > 0, \quad |\rho| < 1. \tag{15}$$

The common factor $1 - g\rho^2$ cancels from the cluster-variance ratio, giving $\alpha_A = (\sigma_2^2 + g\sigma_1^2)/(\sigma_1^2 + \sigma_2^2)$ and $\alpha_D = (\sigma_1^2 + g\sigma_2^2)/(\sigma_1^2 + \sigma_2^2)$. Define

$$\begin{aligned} I_g &= \alpha_A \sigma_1^{-2g} + \alpha_D \sigma_2^{-2g}, \\ K_g &= \frac{\sigma_1}{\sigma_2} \alpha_D \sigma_1^{-2g} + \frac{\sigma_2}{\sigma_1} \alpha_A \sigma_2^{-2g}. \end{aligned} \tag{16}$$

**Proposition 3.6.** For (15),

$$z(g, h) = (1 - g\rho^2)^{-g} (I_g - h\rho K_g). \tag{17}$$

Both $I_g$ and $K_g$ are positive. If $\rho \leq 0$, the budget is positive throughout the square and nondecreasing in $h$. If $\rho > 0$, its unique root as a function of $h$ is

$$h^\circ(g) = \frac{I_g}{\rho K_g}, \tag{18}$$

which lies in $(0,1]$ exactly when $\rho K_g \geq I_g$. At a root the direction is nonzero and leverage diverges. For $\rho > 0$ and $g > 0$, the curve lies above the diagonal exactly when $\rho < I_g/(gK_g)$; it can also lie below and cross the diagonal.

*Proof.* Directly from the recursion,

$$w_1 = \frac{\alpha_A - h\rho(\sigma_1/\sigma_2)\alpha_D}{[\sigma_1^2(1 - g\rho^2)]^g}, \qquad w_2 = \frac{\alpha_D - h\rho(\sigma_2/\sigma_1)\alpha_A}{[\sigma_2^2(1 - g\rho^2)]^g}. \tag{19}$$

Adding gives (17). Positivity in (16) proves the sign and root claims. The two-target residualization matrix has determinant $1 - h^2\rho^2 > 0$, so both weights cannot vanish simultaneously. The diagonal comparison follows by rearranging (18); Section 4.1 gives an explicit crossing. ▫

At $(1,1)$ the covariance correction and residual target match exactly through block inversion. Away from this point the two operations need not match. This interpretation helps explain the construction, but the ordering $g > h$ or $h > g$ alone is not a stability criterion. In particular, the singular curve can lie on either side of the diagonal. The rigorous general distinction is the long-only edge in Proposition 3.5, together with the possibility of budget cancellation when residualization is active.

### 3.5 Non-monotonicity of the diagonal allocation

A continuous path need not move monotonically between its endpoints or remain on the segment joining them. We characterize this issue for two assets under the exponential leaf. Put $v = \sigma_2^2/\sigma_1^2$ and let $b_A(\gamma), b_D(\gamma)$ denote the targets reaching the two leaves. The common Schur factor cancels on normalization, so

$$x_1(\gamma) = \frac{v^\gamma b_A(\gamma)}{b_D(\gamma) + v^\gamma b_A(\gamma)}. \tag{20}$$

**Proposition 3.7.** For (15), the diagonal path is constant if and only if $\sigma_1 = \sigma_2$, in which case it equals $(1/2,1/2)$. If $\rho = 0$ and the variances differ, $x(0) = x(1)$ but $x(1/2) \neq x(0)$, so the distances to both endpoints are non-monotone. More generally, on an interval with nonzero budget, $x_1$ is monotone if and only if

$$\Psi(\gamma) = [b_A{}'(\gamma) + b_A(\gamma)\log v]b_D(\gamma) - b_A(\gamma)b_D{}'(\gamma) \tag{21}$$

has a constant weak sign. If $Z_\Sigma$ is empty, both Euclidean distances to the endpoint portfolios are monotone on $[0,1]$ if and only if $x_1$ is monotone there.

*Proof.* Equal variances give equal branch factors and targets, so (20) is $1/2$. If $v \neq 1$ and $\rho \neq 0$, the endpoint difference is $x_1(1) - x_1(0) = \rho\sqrt{v}(v - 1)/[(1 + v)(1 + v - 2\rho\sqrt{v})] \neq 0$, so the path is not constant. It remains to consider unequal variances with zero correlation. For $\rho = 0$, define $r = v^\gamma b_A/b_D$. Then $r(\gamma) = v^\gamma(v + \gamma)/(1 + \gamma v)$ and $r(0) = r(1) = v$. With $s = \sqrt{v}$,

$$r(1/2) - v = -\frac{s(s-1)(s^2-s+1)}{2+s^2}, \tag{22}$$

which is nonzero for $s \neq 1$. A nonnegative distance that is zero at both endpoints and positive inside cannot be monotone. Differentiating (20) gives $x_1{}' = v^\gamma \Psi/(b_D + v^\gamma b_A)^2$, proving the sign criterion even where an individual target vanishes. Finally, $x_2 = 1 - x_1$ implies $\| x(\gamma) - x(\gamma_j) \|_2 = \sqrt{2}|x_1(\gamma) - x_1(\gamma_j)|$. Monotone $x_1$ stays between its endpoints and gives monotone distances. Conversely, continuity and monotonicity of both distances exclude crossing beyond an endpoint and returning; within the endpoint interval the distance to the starting point determines monotonicity of $x_1$. If the endpoints coincide, the distances can be monotone only when the path is constant. ▫

The parameter is therefore not a convex blending weight. Nor does it only control cross-block information: even when $B = 0$, the branch interpolation and leaf exponent change the interior allocation at different rates. This dependence motivates the comparison of leaf rules in Section 5.

## 4 Numerical exercises and simulations

The theoretical results distinguish the stability of the matrix calculations from the existence of the normalized portfolio. This section illustrates that distinction, compares the interior allocation with the augmented formulation, and examines how sample covariance estimation affects the occurrence of budget cancellation. The examples use the exponential leaf unless stated otherwise.

### 4.1 Singularities and non-monotone allocations

Consider $\Sigma = \begin{pmatrix} 400 & 18 \\ 18 & 1 \end{pmatrix}$, with variance ratio 400 and correlation 0.9. The diagonal budget vanishes at $\gamma = 0.1229033$ and $\gamma = 0.2217569$. Both covariance eigenvalues are positive, yet the normalized portfolio is undefined at these two interior points. Its leverage diverges as either point is approached. Formula (18) gives $h^\circ(0.2) = 0.1950536 < 0.2$, showing that the singular curve can lie below the diagonal; its two diagonal crossings are precisely the stated roots.

A coarse grid can miss this phenomenon. For $\Sigma = \begin{pmatrix} 400 & 20\rho \\ 20\rho & 1 \end{pmatrix}$ with $\rho = 0.86406$, all eleven diagonal budgets at $0,0.1,\ldots,1$ are positive, with a minimum of approximately 0.017. Nevertheless, the budget has two roots, approximately 0.16679 and 0.16815, between adjacent grid points. Sign-change detection therefore gives only a lower bound on the frequency of singularities. A tangential zero can also be missed.

Non-monotonicity does not require a singularity. For $\Sigma = \begin{pmatrix} 1 & -2 \\ -2 & 8 \end{pmatrix}$, the endpoints are $x(0) = (8/9,1/9)$ and $x(1) = (10/13,3/13)$. The Euclidean distance to minimum variance is 0.0333 at $\gamma =$ $0.1$ but 0.1689 at $\gamma = 0.4$; the first allocation has already passed the endpoint weight. Even with zero correlation, $\Sigma = \mathrm{diag}(1,4)$ gives $x(0) = x(1) = (4/5,1/5)$ and $x(1/2) = (3/4,1/4)$. These calculations illustrate Proposition 3.7 without appealing to estimation error.

An individual target can vanish without a normalization failure. For $\Sigma = \begin{pmatrix} 4 & 3/2 \\ 3/2 & 1 \end{pmatrix}$, $b_A$ is zero at $\gamma = (\sqrt{10} - 2)/3$, while $x_1$ passes smoothly and decreasingly through zero. This is why (21) uses the derivative numerator rather than a logarithmic derivative requiring both targets to be nonzero.

## 4.2 Comparison with the augmented formulation

The separated and augmented constructions use the same block identity, but their interior allocations differ. A numerical exercise on 200 random covariance matrices, with dimensions between 3 and 8, uses sample correlations from $\max(2n, 20)$ Gaussian draws and lognormal volatilities. For the augmented implementation with HRP cluster fitness and inverse-variance terminal weights, the supremum-norm deviation from minimum variance at full coupling has median 0.010 and maximum 0.14. With minimum-variance fitness, the uncoupled hierarchy instead differs from HRP by a median of 0.005 and up to 0.07. These comparisons concern the specified implementations, rather than all possible choices within Cotton’s framework. Wuebben (2026, Section 3.2) also distinguishes the minimum-variance-fitness endpoint from HRP.

To compare the interiors without an endpoint discrepancy, take

$$\Sigma = \begin{pmatrix} 1 & 0.6 & 0.375 & 0.375 \\ 0.6 & 1 & 0.375 & 0.375 \\ 0.375 & 0.375 & 2.25 & 0.9 \\ 0.375 & 0.375 & 0.9 & 2.25 \end{pmatrix}. \tag{23}$$

The two exchangeable blocks have volatilities 1 and 1.5, within-block correlations 0.6 and 0.4, and uniform cross-block correlation 0.25. For this example the augmented HRP-choice implementation, with each sleeve allocation mapped back by $x = y/b$ componentwise, agrees with minimum variance at full coupling to within $10^{-15}$ in supremum norm. The exchangeable structure makes the inverse-variance and minimum-variance splits coincide. Table 1 shows that agreement at the endpoints does not make the two interior families equivalent.

**Table 1.** $\ell_1$ distances between the separated allocation and the augmented HRP-choice implementation on (23).

| **Parameter** $\gamma$ | **0.25** | **0.50** | **0.75** |
| --- | --- | --- | --- |
| $\Vert x_{\mathrm{DSA}} - x_{\mathrm{HMV}} \Vert_1$ | 0.0152 | 0.0112 | 0.0020 |

A related issue is the source of instability. Wuebben (2026) reports large intermediate-parameter losses in simulations and discusses conditioning of the augmented blocks. Lemma 3.1 applies to unrescaled Schur blocks formed from any positive definite input, including a sample estimate. A bound whose denominator approaches zero is not, by itself, evidence that the actual condition number diverges. In an augmented implementation, rescaling by small residual-target entries can introduce a different conditioning problem; budget normalization can introduce another. The present analysis does not identify which mechanism produced the outliers in Wuebben’s implementation. It shows why the conditioning of unrescaled Schur blocks and the conditioning of normalization should be examined separately.

### 4.3 Leverage and conditioning under covariance estimation

The balanced generator consists of two eight-asset equicorrelated blocks with correlations 0.55 and 0.20. Volatilities are drawn once as $0.25\exp(N(0, 0.35^2))$ and then held fixed. The volatility draw uses NumPy’s `default_rng`, seeded by the CRC-32 of the design name `balanced 8+8`. The cross-block correlation is constant at $\beta = 0.15$, giving $B = \beta\sigma_A\sigma_D^\mathsf{T}$. The top split is the true block boundary and subsequent splits are midpoints. If a population covariance has smallest eigenvalue at most $10^{-10}$, its eigenvalues are floored at that level; sample covariances are not clipped.

A sample covariance is estimated from $T$ Gaussian observations and used for allocation; the population covariance is available for evaluation. The observation draws use a single `default_rng(7)` stream: first the individual draws at $T = 2000$ and $T = 40$, followed by 200 draws at each of $T = 40,250,2000$. Table 2 summarizes the individual draws over a $21 \times 21$ parameter grid. The edge $h = 0$ has leverage one to numerical precision, as Proposition 3.5 requires. Gaussian observations are obtained by applying a Cholesky factor of the population covariance to standard normal draws. The condition-number diagnostic includes non-root propagated covariances and principal blocks used in linear solves; it excludes the full input covariance.

**Table 2.** Maximum gross leverage by part of the parameter square, and the range of the largest condition number among intermediate covariance blocks.

| Sample size $T$ | $g > h$ | $h > g$ | Diagonal | Largest condition number |
| --- | --- | --- | --- | --- |
| 2000 | 1.34 | 23.5 | 1.40 | 40.1 throughout |
| 40 | 1.73 | 12.1 | 1.86 | 56.6 to 67.3 |

Leverage varies by more than an order of magnitude, whereas the maximum condition number is constant in the first draw and varies by less than 19% in the second. It is independent of $h$ in both cases. These observations are consistent with the analytical distinction: the normalized portfolio can become highly leveraged through cancellation in $z$, even though the intermediate metrics satisfy (9).

For the 200 draws at each sample size, checking budgets for sign changes on an $11 \times 11$ grid detects a singularity somewhere in the square in 20.5% of draws at $T = 40$, 11.0% at $T = 250$, and none at $T = 2000$. The rates are lower bounds because grid checks can miss zeros. For this generator, detected singularities become less frequent as the covariance sample increases. This experiment concerns the full square and should not be equated with a test restricted to the diagonal. Nor does it establish how estimation noise moves every individual singular curve.

## 5 Real data analysis

We now examine whether intermediate allocations offer a useful improvement over their endpoints on financial data. The analysis considers volatility, the stated objective, together with benchmark portfolios, return and drawdown, and the leverage required to obtain the volatility reduction. It also checks whether the normalization difficulties identified theoretically occur at the empirical parameter values.

### 5.1 Universes and evaluation protocol

The study uses seven universes of simple daily returns from adjusted prices. Covariances are estimated on a rolling window of 500 observations and target allocations are updated every 21 observations. For the non-crypto universes these are trading days. The mixed calendar of U7 is described below. Assets with annualized volatility below 2% inside an estimation window are excluded by a threshold fixed in advance; this removes SHY from U2 and no other asset. Each covariance is rescaled to unit mean variance before allocation. By (10), this leaves exponential-leaf portfolios unchanged, while specifying the units for the linear leaf.

The split rule is $S = (\text{merge height,midpoint})$. We refer to the two children of the top split as sleeves. Table 3 records their median sizes and the frequency with which those sizes change. A stable size does not imply stable membership. Appendix A lists the tickers and exact dates.

**Table 3.** Empirical universes and top-level splits. The effective dimension follows the volatility screen; the two sleeve sizes are medians.

| Code | Universe | $n$ | Effective $n$ | Period | Sleeves | Changes | Updates |
| --- | --- | --- | --- | --- | --- | --- | --- |
| U1 | US megacaps | 30 | 30 | 2014–2025 | 1 / 29 | 8% | 120 |
| U2 | Bond and equity ETFs | 16 | 15 | 2010–2025 | 7 / 8 | 13% | 168 |
| U3 | 20 megacaps and 4 duration ETFs | 24 | 24 | 2014–2025 | 4 / 20 | 8% | 120 |
| U4 | 9 sector SPDRs and 5 factor ETFs | 14 | 14 | 2014–2025 | 1 / 13 | 0% | 120 |
| U5 | Commodities and equity ETFs | 10 | 10 | 2010–2025 | 2 / 8 | 8% | 168 |
| U6 | 8 country ETFs and 2 rates ETFs | 10 | 10 | 2010–2025 | 2 / 8 | 0% | 168 |
| U7 | Crypto and liquid ETFs | 7 | 7 | 2018–2025 | 2 / 5 | 15% | 116 |

There are 980 allocation updates in total. U7 combines a seven-day crypto calendar with ETF trading days. ETF prices are forward-filled over weekends and holidays, so 28.6% of its return rows are weekends with zero returns for every ETF. Volatility is annualized with $\sqrt{252}$ throughout, including U7. Using $\sqrt{365}$ would multiply all U7 volatilities by approximately 1.20 without changing within-universe volatility ratios or the paired daily-return tests. This rescaling does not remove the effect of asynchronous calendars and zero-filled ETF returns on covariance estimation.

Between target updates the return calculation uses constant portfolio weights, $R_t^{\mathsf{T}} x$. This is a constant-weight convention rather than the return of positions allowed to drift. The turnover calculation below records changes in target weights and ignores the trading required to maintain those weights between updates. Financing and short-borrow costs are also excluded. The universes are fixed lists of current tickers, so the equity panels are subject to survivorship and selection effects shared by the strategies compared.

The seven universes are not independent samples. U1 and U3 share 20 tickers and their equal-weighted daily returns have correlation 0.98. U4 shares no ticker with either, but the corresponding correlations are 0.95 with U1 and 0.93 with U3. These panels represent distinct allocation problems with substantial common market exposure.

Weights for each parameter value are estimated from past windows. The best fixed $\gamma$, however, is selected from the eleven-point diagonal grid using volatility over the subsequent evaluation sample as a whole. All references to the best parameter or optimum below have this retrospective meaning. They do not represent a parameter chosen in advance or re-estimated by a nested validation procedure.

## 5.2 Budget diagnostics

Under the exponential leaf, no nonpositive budget is detected on the eleven-point diagonal grid in any of the 980 estimation windows. A denser check with 201 points and local refinement at each window’s minimum also finds none. The smallest observed ratio of net to gross exposure is 0.16, on U4. These checks indicate that normalization did not fail at the examined resolution. Proposition 3.4 and the grid-miss example prevent interpreting this as a proof that every empirical singular set is empty.

The terminal rule materially changes this finding. With the linear divisor, the eleven-point check finds at least one nonpositive diagonal budget on 120 of 168 windows of U2 and 100 of 120 of U3. The denser check detects a zero on 127 and 119 windows, respectively, and none in the other universes. The linear-leaf performance comparisons retain only windows passing the eleven-point positivity screen. They consequently use 48 windows for U2 and 20 for U3; they are not full-period comparisons with the exponential-leaf results. Under the exponential leaf the same screen excludes no window.

## 5.3 Volatility and benchmark comparisons

Table 4 gives annualized out-of-sample volatility at HRP, the retrospectively best grid point and minimum variance. Table 5 adds Ledoit–Wolf shrinkage minimum variance (LW-MVO; Ledoit and Wolf 2004), equal weight (EW), and long-only minimum variance (LO-MVO). Portfolio estimation is out of sample in the rolling-window sense; parameter selection has the qualification stated above.

Paired tests use differences of squared daily returns, so their estimand is a difference in second moments rather than centred variances. In the reported samples, the squared mean is below 0.5% of the second moment and the rankings agree. Daily mean returns are at most 6.9 basis points and daily standard deviations range from 20 to 105 basis points. Standard errors use the Newey–West estimator (Newey and West 1987), with Bartlett weights and lag $\lfloor 4(T/100)^{2/9} \rfloor = 8$ for these series. Reported $p$-values include a Bonferroni correction for the eleven parameter values. This adjustment concerns multiple testing and does not turn retrospective selection into a tradable selection rule.

**Table 4.** Annualized volatility of the diagonal family. Percentage differences compare the best grid point with the indicated endpoint; $p$-values are adjusted across eleven parameter values within each universe. A dash denotes an endpoint optimum.

| | HRP | Best $\gamma$ | Best | MVO | vs HRP | $p$ | vs MVO | $p$ |
|---|---|---|---|---|---|---|---|---|
| U1 | 0.1600 | 0.8 | 0.1440 | 0.1475 | −10.0% | <0.001 | −2.4% | 0.021 |
| U2 | 0.0441 | 0.9 | 0.0324 | 0.0328 | −26.6% | <0.001 | −1.4% | 1.000 |
| U3 | 0.0629 | 1.0 | 0.0377 | 0.0377 | −40.0% | <0.001 | — | — |
| U4 | 0.1659 | 1.0 | 0.1435 | 0.1435 | −13.5% | <0.001 | — | — |
| U5 | 0.1102 | 1.0 | 0.0857 | 0.0857 | −22.2% | <0.001 | — | — |
| U6 | 0.0665 | 1.0 | 0.0409 | 0.0409 | −38.6% | <0.001 | — | — |
| U7 | 0.0946 | 1.0 | 0.0876 | 0.0876 | −7.4% | 0.049 | — | — |

**Table 5.** Annualized volatility of benchmark allocations, with the best diagonal value repeated for comparison.

| | Best diagonal | LW-MVO | EW | LO-MVO |
|---|---|---|---|---|
| U1 | 0.1440 | 0.1457 | 0.1729 | 0.1442 |
| U2 | 0.0324 | 0.0306 | 0.0827 | 0.0422 |

| | Best diagonal | LW-MVO | EW | LO-MVO |
| --- | --- | --- | --- | --- |
| U3 | 0.0377 | 0.0478 | 0.1498 | 0.0535 |
| U4 | 0.1435 | 0.1414 | 0.1714 | 0.1451 |
| U5 | 0.0857 | 0.0859 | 0.1304 | 0.0982 |
| U6 | 0.0409 | 0.0466 | 0.1448 | 0.0571 |
| U7 | 0.0876 | 0.0894 | 0.2090 | 0.0910 |

Two findings should be separated. Minimum variance has lower volatility than HRP on all seven universes. On five of them it is also the best point in the family, with a significant improvement over HRP after the within-universe correction, most weakly on U7 ($p = 0.049$). This endpoint comparison does not establish a benefit from choosing an intermediate allocation.

The additional benefit occurs most clearly on U1: $\gamma = 0.8$ has volatility 2.4% below minimum variance, with adjusted $p = 0.021$. A further Bonferroni correction across seven universes gives $p = 0.147$. Thus the interior finding is significant within U1 but not across the study. U2 has an interior optimum at 0.9, with a reported reduction of 1.4% relative to minimum variance, but the difference is not significant. On the remaining five universes the optimum is 1.0.

Benchmark comparisons further limit the interpretation. On U1 the best diagonal point is 1.2% below LW-MVO and only about 0.1% below LO-MVO. Shrinkage has lower volatility than the entire diagonal family on U2 and U4, by 5.8% and 1.5%. Conversely, the best diagonal point is below LW-MVO by 21.1%, 12.4% and 2.1% on U3, U6 and U7; U5 is close, with a 0.3% difference. It is below EW and LO-MVO on every panel. These additional comparisons do not supply selection-adjusted significance tests, so small margins should not be read as established superiority.

Subsample exercises show some stability of the U1 optimum: the selected parameter is 0.9 in the first half and 0.8 in the second, with reductions relative to HRP of 9.5% and 11.5%. On U2 it moves from 1.0 to 0.7, consistent with a relatively flat high-parameter region. U3 and U4 move to 0.9 in one half, while U5, U6 and U7 remain at 1.0 in both. These remain retrospective subsample comparisons.

Under the linear leaf, U1’s best parameter moves to 0.9 and remains 2.1% below minimum variance, with within-universe adjusted $p < 0.001$; the two half-sample optima are again 0.9 and 0.8. On the 48 retained windows of U2 its optimum is the endpoint. Only 20 U3 windows remain, too few for the reported comparison. On U4–U7 the endpoint remains optimal. The U1 interior result therefore survives this specification change, but the severe window exclusions on U2 and U3 demonstrate that the terminal rule also affects feasibility.

These outcomes are consistent with, rather than a test of, the local analysis in Cotton (2026b). For a smooth bridge exact at minimum variance, his small-noise result permits either an interior optimum or full coupling, depending on the derivative of the noise cost. The displacement is of second order and the local gain of fourth order in the noise scale. Applying such an argument here requires the additional noise, smoothness and nondegeneracy assumptions of that analysis; endpoint exactness and continuity alone are insufficient.

### 5.4 Return and drawdown

Variance reduction does not imply improvement in every performance measure. Table 6 retains annualized return, Sharpe ratio and maximum drawdown for the three allocations. On U5 and U6, the best-volatility allocation also improves on HRP in Sharpe ratio and drawdown. On U2, U3 and U7 it has a lower Sharpe ratio but a shallower drawdown. On U1 and U4, return falls more than volatility, while drawdown changes little or worsens. In particular, U4’s Sharpe ratio falls from 0.81 to 0.37 and its maximum drawdown deepens from −35.5% to −37.0%. These differences matter when assessing the economic use of a minimum-variance objective.

**Table 6.** Annualized return, Sharpe ratio (SR) and maximum drawdown (DD). Best denotes the volatility-minimizing grid point, not a Sharpe-ratio optimum.

| | HRP return | SR | DD | Best return | SR | DD | MVO return | SR | DD |
|---|---|---|---|---|---|---|---|---|---|
| U1 | 17.3% | 1.08 | −31.6% | 12.3% | 0.86 | −31.1% | 10.1% | 0.69 | −32.0% |
| U2 | 3.1% | 0.69 | −14.6% | 2.0% | 0.62 | −9.5% | 1.9% | 0.58 | −9.7% |
| U3 | 4.6% | 0.73 | −19.4% | 2.1% | 0.55 | −12.8% | 2.1% | 0.55 | −12.8% |
| U4 | 13.4% | 0.81 | −35.5% | 5.4% | 0.37 | −37.0% | 5.4% | 0.37 | −37.0% |
| U5 | 6.2% | 0.57 | −29.2% | 7.1% | 0.83 | −16.6% | 7.1% | 0.83 | −16.6% |
| U6 | 2.4% | 0.36 | −23.6% | 2.3% | 0.55 | −15.6% | 2.3% | 0.55 | −15.6% |
| U7 | 7.7% | 0.81 | −25.9% | 5.7% | 0.65 | −22.6% | 5.7% | 0.65 | −22.6% |

### 5.5 Leverage caps and turnover

Mean gross leverage rises with $\gamma$ on every universe. At the minimum-variance endpoint it is 2.06, 2.61, 2.99, 3.65, 2.32, 2.07 and 2.14 for U1–U7, respectively. To examine its role, each period’s allocation is blended towards equal weights until a specified gross-leverage cap is met. Table 7 reports the best parameter under each cap.

**Table 7.** Percentage volatility reduction relative to HRP at the best diagonal parameter after applying the indicated leverage cap.

| Cap | U1 | U2 | U3 | U4 | U5 | U6 | U7 |
|---|---|---|---|---|---|---|---|
| 1.0 | 4.7% | 0.0% | 0.0% | 4.7% | 6.1% | 0.0% | 0.0% |
| 1.5 | 9.7% | 21.6% | 11.0% | 10.3% | 18.6% | 12.3% | 3.5% |
| MVO level | 10.1% | 26.7% | 32.8% | 14.8% | 22.4% | 37.1% | 5.6% |
| None | 10.0% | 26.6% | 40.0% | 13.5% | 22.2% | 38.6% | 7.4% |

The MVO-level cap is each universe’s full-sample mean gross leverage at the unconstrained endpoint. It is a descriptive sensitivity, not a cap set in advance. Applied period by period, it trims high-leverage windows even for a portfolio with that mean leverage. This reduces part of the gain on U3, U6 and U7 and slightly increases it on U1, U2, U4 and U5.

At a cap of one, four universes lose the entire volatility gain under this blending rule. At 1.5, more than three-quarters remains on U1, U2, U4 and U5, less than one-third on U3 and U6, and approximately half on U7. U1’s uncapped optimum has mean gross leverage 1.35. These results show that the unconstrained gains can depend materially on short positions. They do not establish the best achievable constrained allocation, since blending an unconstrained solution towards equal weights is different from solving a constrained minimum-variance problem or constructing a constrained recursive family.

The recorded target-weight turnover has a smaller cost effect under the stated assumptions. At 10 basis points one way, with weights aligned by ticker across updates, HRP costs 2–22 basis points per year. The best diagonal allocation costs an additional 4–20 basis points on six universes and 47 basis points on U4. Turnover generally rises with $\gamma$, but not monotonically: MVO trades less than $\gamma = 0.9$ on U2, U3 and U6, and less than half as much on U3. Since these figures exclude drift-related trading, financing and borrowing costs, they are a sensitivity calculation rather than a complete implementation-cost assessment.

## 6 Conclusion and further developments

We have studied a recursive allocation in which the Schur-complement covariance and the residualized target are propagated separately. With the stated branch factors and terminal rule, the construction recovers tree-matched HRP and unconstrained minimum variance exactly. The separation allows the two operations to be analysed directly and identifies a distinction that is important for implementation: positive definite, spectrally bounded intermediate matrices do not guarantee that the resulting direction can be normalized to a fully invested portfolio.

The theoretical results make this distinction precise. The unnormalized allocation is real-analytic and never vanishes for a nonzero target, while its budget can vanish at finitely many points on the diagonal. Metric deformation alone remains strictly long-only. Target residualization can instead produce offsetting exposures whose net value is zero. For two assets the singular set is explicit and can cross the diagonal. The numerical exercises confirm that substantial changes in leverage need not be accompanied by comparable changes in matrix conditioning. Thus the analytical value of the separated construction lies in explaining both how the endpoints are connected and why the normalized connection can fail.

The empirical results support a more limited performance conclusion. The best diagonal allocation reduces volatility relative to HRP on all seven universes, but five optima are minimum variance itself. U1 has an interior improvement of 2.4% over minimum variance, significant after correction within that universe but not across the study, and close in magnitude to the performance of long-only minimum variance. Shrinkage performs better on two universes, and a gross-leverage cap of one removes the gain on four under the specified blending rule. These results do not establish uniform superiority of the family. They identify where an intermediate allocation may be useful and which constraints can remove that usefulness.

Several further developments follow. The first is parameter selection using information available before the evaluation period. The time-varying approach of Knežević and Posedel Šimović (2026) and the reliability-based damping studied by Cotton (2026a) offer relevant directions, but an estimation-loss criterion need not minimize portfolio variance. A selection rule must be assessed with parameters fixed before the returns used to evaluate it. A second direction is to incorporate long-only or gross-exposure constraints within the recursion, rather than impose them by subsequent blending. The constrained hierarchical literature provides a natural starting point.

A third question is whether covariance shrinkage and allocation damping are substitutes or complementary regularizations. The present analysis compares them as alternatives; it does not determine the value of combining them. Finally, certified investigation of the singular set across broader data panels and shorter estimation windows would clarify the limits of grid-based diagnostics. Moreover, node-dependent parameters that we examine in an independent research would extend the same questions beyond a common parameter pair. The central requirement in each development is to evaluate covariance information, budget normalization and investment constraints together.

## Appendix A Data and sample details

The panels use Yahoo Finance adjusted closing prices obtained with automatic adjustment in yfinance, retrieved on 5 and 6 September 2026. Prices are forward-filled and converted to simple daily returns. The requested ticker lists are fixed over each sample; all requested tickers are present. The low-volatility screen, calendar convention and return calculation are described in Section 5.1. The dates in Table A1 delimit the return panels and the first portfolio update. The final return date is 30 December 2025 for every universe.

**Table A1.** Ticker lists, first return and first allocation update. Update counts are given in Table 3.

| Universe | Tickers | First return | First update |
| --- | --- | --- | --- |
| U1 | AAPL, MSFT, GOOGL, AMZN, META, NVDA, JPM, V, JNJ, WMT, PG, MA, HD, CVX, XOM, ABBV, PFE, KO, PEP, MRK, BAC, COST, TMO, AVGO, CSCO, ACN, MCD, ADBE, ORCL, LLY | 2014-01-03 | 2015-12-29 |
| U2 | SPY, QQQ, IWM, EFA, EEM, VNQ, TLT, IEF, SHY, AGG, BND, LQD, HYG, TIP, EMB, MUB | 2010-01-05 | 2011-12-28 |
| U3 | AAPL, MSFT, GOOGL, AMZN, META, NVDA, JPM, JNJ, WMT, PG, XOM, CVX, KO, PEP, MRK, HD, MA, V, ADBE, CSCO, TLT, IEF, LQD, AGG | 2014-01-03 | 2015-12-29 |
| U4 | XLK, XLF, XLE, XLV, XLI, XLY, XLP, XLU, XLB, MTUM, QUAL, USMV, VLUE, SIZE | 2014-01-03 | 2015-12-29 |
| U5 | GLD, SLV, DBC, DBA, SPY, IWM, EFA, EEM, QQQ, VNQ | 2010-01-05 | 2011-12-28 |
| U6 | EWJ, EWG, EWU, EWC, EWA, EWY, EWZ, EWW, TLT, IEF | 2010-01-05 | 2011-12-28 |
| U7 | BTC-USD, ETH-USD, SPY, QQQ, IWM, GLD, TLT | 2018-01-03 | 2019-05-18 |

## Appendix B Numerical verification summary

The algebraic results admit direct numerical checks, although numerical agreement is not a proof. The verification exercise for the eigenvalue floor gives a smallest ratio $\lambda_{\min}(C)/\lambda_{\min}(\Sigma) = 1.002$ over 200 random universes. HRP recovery has worst observed error $10^{-16}$ and minimum-variance recovery relative error $6 \times 10^{-16}$. The closed form in (22) agrees with the recursion to $1.8 \times 10^{-15}$ over 59 values of $v$ in $[0.05,20]$. On the long-only edge, the largest deviation of gross leverage from one is $2 \times 10^{-16}$.

For the two-asset examples in Section 4.1, the roots of the high-correlation example are 0.1229033 and 0.2217569, and (18) gives $h^{\circ}(0.2) = 0.1950536$, with zero budget there to numerical precision. For the grid-miss example at the stated correlation 0.86406, the roots are approximately 0.16679 and 0.16815, despite positive budgets at all eleven coarse-grid points. These calculations illustrate the analytical results; in particular, a finite search for roots cannot establish the general finiteness assertion of Proposition 3.4.